\documentclass[aps,pra,reprint,10pt,longbibliography,amsmath,amssymb,superscriptaddress]{revtex4-2}
\usepackage{graphicx,bm,mathtools}
\usepackage[colorlinks=true,citecolor=blue,linkcolor=blue,urlcolor=blue]{hyperref}
\newcommand{\ket}[1]{\lvert#1\rangle}
\newcommand{\bra}[1]{\langle#1\rvert}
\newcommand{\abs}[1]{\lvert#1\rvert}
\newcommand{\gc}{g_{\mathrm c}}
\newcommand{\eps}{\varepsilon}
\begin{document}
\title{Discriminative Scaling of Quantum Criticality from Competing Phase Descriptions}
\author{Dan-Bo Zhang}
\email{dbzhang@m.scnu.edu.cn}
 \affiliation{Key Laboratory of Atomic and Subatomic Structure and Quantum Control (Ministry of Education), Guangdong Basic Research Center of Excellence for Structure and Fundamental Interactions of Matter, and School of Physics, South China Normal University, Guangzhou 510006, China}
 \affiliation{Guangdong Provincial Key Laboratory of Quantum Engineering and Quantum Materials, Guangdong-Hong Kong Joint Laboratory of Quantum Matter, and Frontier Research Institute for Physics, South China Normal University, Guangzhou 510006, China}
\begin{abstract}
A continuous quantum transition separates phases with distinct physical descriptions, while near criticality these descriptions compete to represent the same state. Here we explore a relational perspective on criticality by comparing finite-resource descriptions initialized in neighboring phases but constructed for the same Hamiltonian. Their residual local disagreement $A$ at criticality and a critical crossover width $W$ provide complementary probes of the critical structure. When both quantities share an infrared scale, the energy-operator channel yields $A\propto W^{\nu(d+z)-1}$, where $\nu$, $d$, and $z$ are the correlation-length exponent, spatial dimension, and dynamical exponent. Infinite-chain calculations for nonintegrable Ising and three-state Potts models support the predicted class-dependent powers under imaginary-time evolution, finite-time adiabatic state preparation, and Hamiltonian variational circuits. The agreement across distinct constructions reveals universal critical information encoded in the relations between individually incomplete descriptions.
\end{abstract}
\maketitle

\section{Introduction}
A quantum phase is often understood through a simple representative state and the fluctuations that dress it. This picture becomes precise for gapped systems, where states in the same phase can be connected through local Hamiltonians that preserve the relevant symmetries and the bulk gap above the ground-state space~\cite{Schuch2011,ChenGuWen2011}. At a continuous transition the gap closes, and the critical state develops fluctuations on arbitrarily long length scales. Renormalization organizes these fluctuations through fixed points and scaling operators~\cite{ph_Kadanoff1966,ph_Wilson1971,ph_WilsonFisher1972,ph_BPZ1984,ph_Cardy1986}. The neighboring phases nevertheless supply natural starting pictures of the same system. Understanding how those pictures approach one another therefore offers a way to ask how critical behavior emerges from the phases that surround it.

The distinction between phases is inherently comparative. Phase learning, including learning by confusion, makes use of differences between data drawn from the two sides of a transition~\cite{ph_Wang2016,ph_Carrasquilla2017,vanNieuwenburg2017,ph_Wetzel2017,ph_Hu2017,ph_Arnold2022,ph_Greplova2020}. Fidelity, geometric phases, and information geometry characterize changes in quantum states and their geometric response across transitions~\cite{ph_Zanardi2006,ph_You2007,ph_Zanardi2007,ph_Venuti2007,Zhu2006Geometric}. Phase-informed variational constructions extend this comparative viewpoint to approximate states and their improvement~\cite{Shi2023,Huang2026,mt_Bosse2024,mt_Traps2025}. At a critical target, two finite-resource constructions can remain different even when they address the same Hamiltonian. Their disagreement retains the imprint of distinct phase references, while its evolution with resources provides a relational probe of the underlying critical structure. The relation between the descriptions, rather than either approximation alone, becomes the object of study.

\begin{figure}[t]
\centering\includegraphics[width=.82\columnwidth]{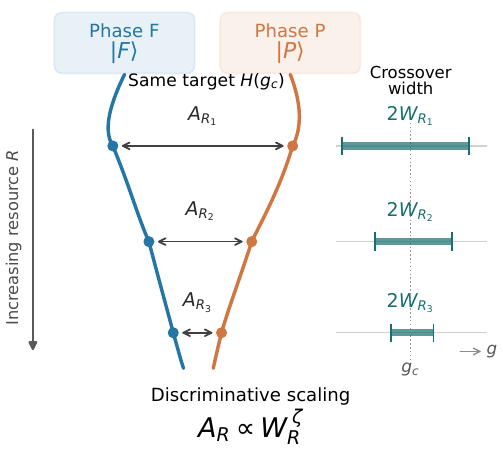}
\caption{\label{fig:concept}Competing phase descriptions as a probe of criticality. Two phase references generate descriptions of the same target Hamiltonian. Increasing the resource $R$ reduces their local disagreement $A_R$ at criticality and narrows the critical crossover window of full width $2W_R$. Their linked contraction defines discriminative scaling.}
\end{figure}

There is good reason to expect such a construction process to carry critical information before an accurate ground state has been reached. Slow sweeps produce excitations governed by the closing gap through the Kibble--Zurek mechanism~\cite{Kibble1976,Zurek1985,Polkovnikov2005,DeGrandiGritsevPolkovnikov2010}, while imaginary-time relaxation can reveal critical exponents during the approach to the ground state~\cite{DeGrandiPolkovnikovSandvik2011,YinMaiZhong2014,ShuYinYao2017,ZhangYin2024}. Finite-entanglement and finite-depth scaling similarly expose universal behavior in states with restricted resources~\cite{Tagliacozzo2008,Pollmann2009,mt_Pirvu2012,mt_BravoPrieto2020,Dreyer2021,Jobst2022,Schneider2026}. These results suggest that the way approximations improve contains more information than their final accuracy alone. For two phase-based descriptions, the resulting question is how their convergence is organized as the target moves through the critical region.

We address this question through two complementary quantities (Fig.~\ref{fig:concept}). The amplitude $A$ measures how much local disagreement remains at the critical target. The second quantity, $W$, is the critical crossover width of their relative improvement. We first introduce both quantities through imaginary-time projection, where improvement has an exact connection to energy fluctuations. We then derive a scaling relation between $A$ and $W$ from a critical operator and its conjugate field. Tests in interacting Ising and three-state Potts chains show how the relation changes with universality class, while coherent sweeps and variational circuits examine its persistence when the construction mechanism changes.

\section{Competing descriptions under imaginary-time projection}
We begin with an infinite extended transverse-field Ising chain,
\begin{equation}
H_{\mathrm I}=-\frac12\sum_j
\left(\sigma_j^z\sigma_{j+1}^z+J_2\sigma_j^z\sigma_{j+2}^z+g\sigma_j^x\right),
\label{eq:ising}
\end{equation}
with $J_2=0.20$. The nearest-neighbor limit $J_2=0$ is exactly solvable by the Jordan--Wigner transformation~\cite{ph_Lieb1961,Pfeuty1970}; its analytical imaginary-time benchmark is discussed in Sec.~\ref{sec:scaling} and derived in Appendix~\ref{app:exact}. The next-neighbor interaction makes the model nonintegrable. The ordered reference $\ket F=\ket0^{\otimes L}$ and the field-polarized reference $\ket P=\ket+^{\otimes L}$ describe the two sides of the transition. To compare them at a common target $g$, we apply the same imaginary-time filter,
\begin{equation}
\ket{\psi_b(\tau,g)}=
\frac{e^{-\tau H(g)}\ket b}{\sqrt{\langle b|e^{-2\tau H(g)}|b\rangle}},
\qquad b=F,P.
\label{eq:ite}
\end{equation}
The filter suppresses high-energy components, while slowly decaying low-energy components retain information about the reference. We evaluate local quantities directly in the thermodynamic limit using infinite time-evolving block decimation (iTEBD)~\cite{mt_Vidal2004,mt_Vidal2007,mt_Orus2008}. Two physical sites are grouped into each matrix-product-state block, so the next-neighbor interactions act between adjacent blocks.

\begin{figure*}[t]
\centering\includegraphics[width=.83\textwidth]{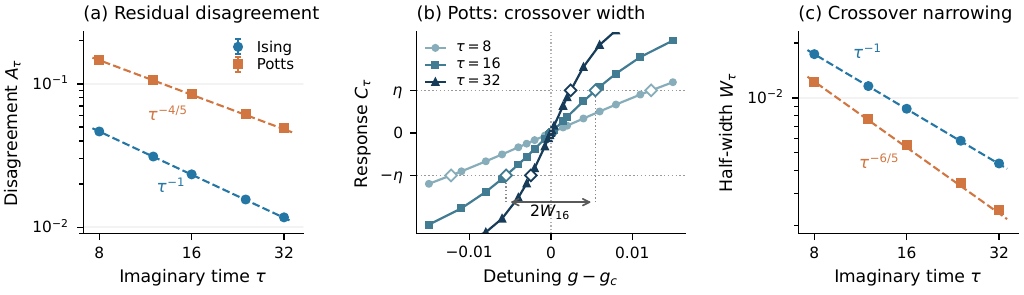}
\caption{\label{fig:ite}Imaginary-time evolution reduces local disagreement and sharpens the comparative response. (a) The disagreement $A_\tau$ decreases in the interacting Ising and Potts chains. (b) In the Potts chain, less detuning is needed at larger $\tau$ to change the centered gain contrast $C_\tau$ by a fixed amount. Open diamonds mark its intersections with $\pm\eta$; their separation is $2W_\tau$. (c) The measured widths narrow with increasing time. Dashed reference slopes are the predictions developed in Sec.~\ref{sec:scaling}: $A_\tau\sim\tau^{-x_\eps}$ and $W_\tau\sim\tau^{-1/\nu}$, with $z=1$. Gains use $\tau_\pm=\tau\pm1/4$ and $\eta=0.35$. The response scan uses Trotter step $1/16$ and bond dimension $36$; widths were checked at finer resolution.}
\end{figure*}

As in conventional critical scaling, we examine both an observable evaluated at the transition and the field interval over which a response changes away from it. Here both are defined by comparing the two descriptions, rather than by probing either one alone. The first observable measures their local disagreement. We compare the interaction and field densities, collected in
$\boldsymbol u=(-\langle\sigma_j^z\sigma_{j+1}^z\rangle/2,-\langle\sigma_j^z\sigma_{j+2}^z\rangle/2,-\langle\sigma_j^x\rangle/2)$.
These operators preserve the Hamiltonian symmetry, so the comparison probes the same fluctuation sector in both branches. At the critical field $g_c$, define
\begin{equation}
A_\tau=\abs{\hat{\boldsymbol n}\cdot
[\boldsymbol u_F(\tau,\gc)-\boldsymbol u_P(\tau,\gc)]}.
\label{eq:A}
\end{equation}
The unit direction $\hat{\boldsymbol n}$ selects a fixed local combination of interaction and field observables. It is fixed independently from the geometry of the equilibrium critical line, checked against low-energy spectral matrix elements~\cite{Zou2020}, and held fixed as resources and construction methods change. Its critical interpretation is developed in Sec.~\ref{sec:scaling}. The resulting $A$ captures the residual disagreement in a specified critical fluctuation channel.

The second quantity concerns how the relative benefit of added resources changes across the transition. At $g_c$, both references retain slowly decaying critical fluctuations. Away from $g_c$, the finite gap progressively favors the fluctuations associated with the nearby phase, changing the balance of their further improvement. Imaginary-time evolution makes this comparison precise. Its normalized equation of motion is $\partial_\tau\ket{\psi_b}=-(H-\langle H\rangle_b)\ket{\psi_b}$. For the energy density $e_b=\langle H(g)\rangle_b/L$, this gives
\begin{equation}
-\partial_\tau e_b=2v_b,\qquad
v_b=\frac{\operatorname{Var}_{b,\tau}(H)}{L}.
\label{eq:variance}
\end{equation}
Thus the energy fluctuations still present in each description determine how rapidly further imaginary-time evolution lowers its energy. We compare their gains over the same interval centered at the evolution time $\tau$: $\tau_\pm=\tau\pm h$, with $h=1/4$ in our energy units. Integrating Eq.~(\ref{eq:variance}) yields
\begin{equation}
\begin{aligned}
G_b(\tau,g)&=e_b(\tau_-,g)-e_b(\tau_+,g)
=2\int_{\tau_-}^{\tau_+}v_b(s,g)\,ds,\\
B_\tau(g)&=\frac{G_F(\tau,g)-G_P(\tau,g)}{G_F(\tau,g)+G_P(\tau,g)}.
\end{aligned}
\label{eq:B}
\end{equation}
For a short interval, $B_\tau$ becomes the difference of the two energy-variance densities divided by their sum. It therefore reveals which phase-based description benefits more from added evolution time, and how that balance varies as $g$ passes through the transition.

We can now ask how much the target field must change to shift this balance of improvement. Subtract its value at the critical target and choose a fixed response height $\eta>0$:
\begin{equation}
\begin{aligned}
C_\tau(g)&=B_\tau(g)-B_\tau(\gc),\\
C_\tau(g_\pm)&=\pm\eta,\qquad
W_\tau=\frac{\abs{g_+-g_-}}{2}.
\end{aligned}
\label{eq:W}
\end{equation}
The two crossings $g_\pm$ define the \emph{critical crossover width} $W_\tau$ within our comparison of competing phase descriptions; the full interval has width $2W_\tau$. A smaller width means that the relative rate of improvement changes more sharply with the target field, as in familiar critical crossover diagnostics. The roots are measured from the full response curve and need not be symmetric about $g_c$. This gain-defined width is one concrete realization of a broader class of relational crossover scales, constructed from how two descriptions respond relative to each other. We use critical fields independently determined from equilibrium calculations.

To compare two universality classes, we also study the three-state Potts chain
\begin{equation}
\begin{split}
H_{\mathrm P}=-\frac13\sum_j\big[&Z_jZ_{j+1}^{\dagger}+Z_j^{\dagger}Z_{j+1}\\
&+J_2(Z_jZ_{j+2}^{\dagger}+Z_j^{\dagger}Z_{j+2})\\
&+g(X_j+X_j^{\dagger})\big],
\end{split}
\label{eq:potts}
\end{equation}
with $J_2=0.10$, $Z\ket a=\omega^a\ket a$, $X\ket a=\ket{a+1\bmod3}$, and $\omega=e^{2\pi i/3}$~\cite{ph_Potts1952,ph_Wu1982}. The references have the same form, with $\ket+$ now the uniform superposition of three local states. We again use the three generator densities multiplying $1,J_2,g$ to define $A$, with an independently fixed direction for this model. Both next-neighbor interactions preserve the respective symmetry and shift the transition away from the nearest-neighbor self-dual point.

Figure~\ref{fig:ite} shows the two contractions directly. Longer evolution reduces the local disagreement and narrows the critical crossover width of the gain contrast. The actual off-critical curves resolve both finite-height crossings, so the width is measured independently of the critical amplitude. In the Ising chain the two quantities decrease at comparable rates; in the Potts chain the width narrows faster than the disagreement falls. The following theory explains why these rates are linked and why their relation differs between the two models.

\section{Discriminative scaling}
\label{sec:scaling}
The two quantities introduced in Sec.~II have distinct, familiar roles in critical scaling: $A_\tau$ probes the local disagreement \emph{at} $g_c$, whereas $W_\tau$ measures the parameter range of the \emph{off-critical} comparative response. Imaginary-time evolution relates them through an evolution-induced length scale, which must be distinguished from the equilibrium correlation length.

\emph{Evolution length and dimensionless detuning.---}
The dynamical exponent $z$ relates excitation energy to spatial extent, $\Delta E\sim\ell^{-z}$. Imaginary-time filtering suppresses modes with $\tau\Delta E\gg1$, leaving the softer modes only partially resolved. It therefore introduces the infrared length
\begin{equation}
\ell_\tau\sim\tau^{1/z}.
\label{eq:filter_length}
\end{equation}
Away from criticality, the target Hamiltonian has a separate equilibrium correlation length $\xi(g)\sim|\lambda(g)|^{-\nu}$, where $\lambda(g)=a_g(g-\gc)+\cdots$ is the relevant tuning field. These lengths compete: the critical regime of the filtered state gives way to an off-critical regime when $\ell_\tau\sim\xi(g)$. The corresponding signed, dimensionless detuning is
\begin{equation}
\mu\equiv\lambda(g)\ell_\tau^{1/\nu}
\sim a_g(g-\gc)\tau^{1/(z\nu)}.
\label{eq:mu}
\end{equation}
Up to nonuniversal metric factors, $|\mu|\sim(\ell_\tau/\xi)^{1/\nu}$. Thus $\mu=0$ at criticality, while $|\mu|=O(1)$ marks the crossover on either side. Below we connect this physical crossover to the \emph{specific} gain-defined width measured in Eq.~(\ref{eq:W}).

\emph{Local disagreement at criticality.---}
The tuning field $\lambda$ couples to the energy operator $\eps$, $\delta H=\lambda\int d^dx\,\eps$. Since the relevant field has scaling eigenvalue $1/\nu$, its conjugate operator has the standard dimension~\cite{ph_BPZ1984,ph_Cardy1986}
\begin{equation}
x_\eps=d+z-\frac1\nu.
\label{eq:dimension}
\end{equation}
On the lattice, the energy-operator channel is selected by the independently fixed direction $\hat{\boldsymbol n}$ in Eq.~(\ref{eq:A}). For $z=1$, the projected state corresponds to a Euclidean strip whose temporal boundaries are set by the two phase references~\cite{CalabreseCardy2006,ph_Cardy1984,AffleckOshikawaSaleur1998}. In the boundary scaling regime, its energy-operator expectation has the leading form $\langle\eps\rangle_{b,\tau}-\langle\eps\rangle_*\simeq a_b\ell_\tau^{-x_\eps}$. Taking the difference between the branches yields
\begin{equation}
A_\tau\sim|a_F-a_P|\ell_\tau^{-x_\eps}
\sim\tau^{-x_\eps/z}.
\label{eq:A_ite_scale}
\end{equation}
This requires a nonzero difference of boundary coefficients and subleading contributions from other operator channels. The local disagreement can therefore survive even when the two branches share the leading correction to their total energy~\cite{ph_Blote1986,ph_Affleck1986}.

\emph{Critical crossover width.---}
The condition $\ell_\tau\sim\xi(g)$ suggests a field window of size $|g-\gc|\sim\ell_\tau^{-1/\nu}$. To show why the \emph{measured} width $W_\tau$ follows this window, we need the relative gain contrast to be controlled by $\mu$. The residual energy density of each branch has the critical scaling form~\cite{DeGrandiPolkovnikovSandvik2011,YinMaiZhong2014}
\begin{equation}
e_b(\tau,g)-e_0(g)
=\tau^{-(d+z)/z}\mathcal E_b(\mu)+\cdots,
\label{eq:energy_scale}
\end{equation}
where $e_0(g)$ is the ground-state energy density. The exponent follows from an excitation energy $\ell_\tau^{-z}$ per correlated volume $\ell_\tau^d$; the two phase references enter through their different functions $\mathcal E_b$. Differentiating at fixed target $g$ and using the ITE energy--variance identity gives $-\partial_\tau e_b=\tau^{-(d+z)/z-1}\mathcal V_b(\mu)$, with $\mathcal V_b(\mu)=[(d+z)/z]\mathcal E_b(\mu)-[\mu/(z\nu)]\mathcal E'_b(\mu)$. For the fixed interval $\tau_\pm=\tau\pm h$, the gains therefore become $G_b\simeq2h\tau^{-(d+z)/z-1}\mathcal V_b(\mu)$.

The common prefactor cancels in the normalized contrast of Eq.~(\ref{eq:B}), leaving
\begin{equation}
B_\tau(g)\simeq\mathcal B(\mu),\qquad
\mathcal B(\mu)=\frac{\mathcal V_F(\mu)-\mathcal V_P(\mu)}
{\mathcal V_F(\mu)+\mathcal V_P(\mu)}.
\label{eq:contrast_scale}
\end{equation}
Applying the finite-height definition in Eq.~(\ref{eq:W}), the roots satisfy $\mathcal B(\mu_\pm)-\mathcal B(0)=\pm\eta$. If these are stable, simple roots, $\mu_\pm$ approach constants and the measured width is
\begin{equation}
W_\tau\simeq\frac{|\mu_+-\mu_-|}{2|a_g|}
\tau^{-1/(z\nu)}\sim\ell_\tau^{-1/\nu}.
\label{eq:W_ite_scale}
\end{equation}
Thus the length comparison $\ell_\tau\sim\xi(g)$ explains \emph{where} the crossover occurs, while the gain-contrast scaling function explains why its two fixed-height crossings define a width with the same exponent. The chosen threshold $\eta$ affects the prefactor, not the leading exponent. For Ising ($\nu=z=1$), both $A_\tau$ and $W_\tau$ scale as $\tau^{-1}$; for three-state Potts ($\nu=5/6$, $z=1$), they scale as $\tau^{-4/5}$ and $\tau^{-6/5}$, respectively, as illustrated in Fig.~\ref{fig:ite}.

The integrable Ising limit provides an exact benchmark. At $J_2=0$ and $g_c=1$, the Jordan--Wigner solution~\cite{Pfeuty1970} shows that the projected references have identical energy densities but different local energy-operator expectations. Using the normalized two-generator projection appropriate to this limit, the mode integrals give $A_\tau\sim(2\sqrt{2}\,\tau)^{-1}$. For $\eta=0.35$, the finite-height gain-contrast roots give $W_\tau\simeq0.15/\tau$ at large $\tau$, with an asymptotic ratio $A_\tau/W_\tau\simeq2.35$ and $\zeta=1$ (Appendix~\ref{app:exact}). The interacting chains test this relation beyond integrability.

\emph{General discriminative scaling.---}
The underlying structure does not require imaginary-time filtering itself. For a different construction with resource $R$, suppose its two phase-based descriptions enter compatible infrared regimes characterized, up to finite branch-dependent factors, by an effective length $\ell_R$. If their leading local disagreement lies in the energy-operator channel and their relative gain contrast has a stable crossover controlled by $\lambda(g)\ell_R^{1/\nu}$, then
\begin{equation}
A_R\sim\ell_R^{-x_\eps},\qquad
W_R\sim\ell_R^{-1/\nu}.
\label{eq:general_scales}
\end{equation}
Eliminating $\ell_R$ yields the discriminative scaling relation
\begin{equation}
A_R=\mathcal C_{\eta,\mathrm{prot}}W_R^\zeta[1+o(1)],
\qquad\zeta=\nu(d+z)-1.
\label{eq:central}
\end{equation}
Its exponent follows from the critical operator and its conjugate relevant field; the prefactor and crossover function can depend on the construction. A nonzero leading operator difference, well-resolved gains, and stable two-sided crossings are essential for this relation to be observed. Finite-resource corrections arise from irrelevant operators and residual short-distance structure~\cite{ph_Wegner1972}.

\begin{figure}[t]
\centering\includegraphics[width=\columnwidth]{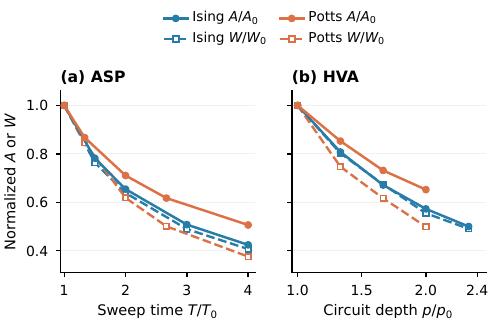}
\caption{\label{fig:constructions}Resource dependence of the two phase-based descriptions under (a) finite-time adiabatic state preparation (ASP) and (b) the Hamiltonian variational ansatz (HVA), for both Ising (blue) and three-state Potts (orange). Solid circles show the local disagreement $A/A_0$, while dashed open squares show the crossover width $W/W_0$. Each series is normalized to its earliest qualified resource; the horizontal axes give relative sweep time $T/T_0$ or circuit depth $p/p_0$, with no identification of the two resource units. The widths are measured from independent finite-height gain-contrast crossings.}
\end{figure}
\begin{figure}[!t]
\centering\includegraphics[width=.82\columnwidth]{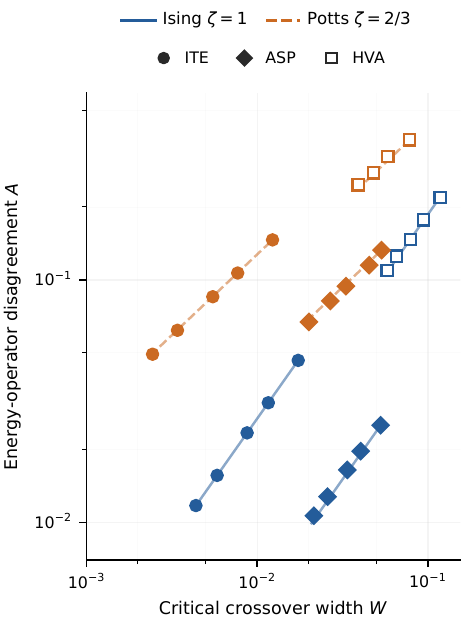}
\caption{\label{fig:intrinsic}Discriminative scaling in the nonintegrable Ising ($\zeta=1$, blue) and three-state Potts ($\zeta=2/3$, orange) chains. Symbols distinguish imaginary-time evolution (ITE), finite-time adiabatic state preparation (ASP), and Hamiltonian variational ansatz (HVA). Each short line has the predicted class-dependent slope and is anchored at that protocol's lowest-resource point, without fitting the exponent. Raw amplitudes are not rescaled between methods. Error bars are omitted for clarity; numerical and root-bracketing sensitivities remain in the source data.}
\end{figure}
\section{Universality beyond imaginary-time evolution}
The critical theory identifies an exponent relation rather than a particular preparation dynamics. Its reach can therefore be tested by replacing imaginary-time filtering with other ways of refining the two phase descriptions. We keep the local observables, comparison direction, critical-field reference, and response height fixed within each model. Coherent ramps create excitations rather than filter them, while variational circuits progressively adjust the competition between noncommuting terms. These mechanisms supply distinct tests of the same disagreement--width relation.

The infinite-chain calculations retain a repeating cell of two two-site blocks. For ITE and ASP, local densities are contracted with the dominant left and right transfer environments~\cite{mt_Vidal2007,mt_Orus2008}. HVA uses a differentiable circuit MPS contraction, with exact finite-causal-cone evaluations at shallow depths~\cite{Jobst2022}. The bond dimension controls numerical truncation independently of the physical resource $T$ or $p$. We extract widths from the measured gain-contrast curves and compare numerical resolutions at the same target fields.

\subsection{Finite-time adiabatic state preparation}
Adiabatic state preparation (ASP) provides a coherent alternative to energy filtering. Write either model as $H=K_1+J_2K_2+gK_x$, with $K_1,K_2,K_x$ the sums of the three local generator densities. The phase references are ground states of $H_F^{\rm ref}=K_1+J_2K_2$ and $H_P^{\rm ref}=K_x$. We evolve each under a ramp of duration $T$,
\begin{equation}
\begin{aligned}
H_b(t)&=H(g)+f_r(t/T)[H_b^{\rm ref}-H(g)],\\
f_r(u)&=(1-u)^r(1+ru).
\end{aligned}
\label{eq:ramp}
\end{equation}
Near a critical endpoint the relevant field vanishes as $\abs{\lambda_b(t)}\propto[(T-t)/T]^r$. Matching its variation time to the inverse gap gives the Kibble--Zurek estimate~\cite{SenSenguptaMondal2008,DeGrandiGritsevPolkovnikov2010,BialonczykDamski2020}
\begin{equation}
\ell_T\sim T^{\kappa_r},\qquad
\kappa_r=\frac{r\nu}{1+r z\nu}.
\label{eq:kz}
\end{equation}
If this scale controls both observables, their resource powers become $A_T\sim T^{-\kappa_r x_\eps}$ and $W_T\sim T^{-\kappa_r/\nu}$. Their relation still has the exponent in Eq.~(\ref{eq:central}), even though both time dependences have changed.

Our principal ASP ramps use $r=2$, with gains measured between $T_\pm=(1\pm1/4)T$. We apply a second-order symmetric gate splitting, evaluating the time-dependent couplings at each step midpoint. The displayed data compare maximum step sizes and bond dimensions $(\delta t,\chi)=(0.05,24)$ and $(0.025,36)$. The two paths end at the same Hamiltonian but generally retain different excitation histories. We evaluate the contrast in windows where both energy gains and the two crossover roots are resolved. In both the Ising and Potts chains, $A$ decreases and $W$ narrows as the sweep time increases; the Potts width contracts more rapidly relative to its disagreement [Fig.~\ref{fig:constructions}].

\subsection{Hamiltonian variational ansatz}
In the Hamiltonian variational ansatz (HVA), increasing circuit depth enlarges the family of states accessible to each phase reference~\cite{mt_Peruzzo2014,mt_McClean2016}. The ansatz alternates the same interaction and transverse-field generators that compete in the Hamiltonian~\cite{Wecker2015,Ho2019,mt_Wiersema2020}, building on alternating-operator constructions~\cite{mt_Farhi2014}. Because these terms do not commute, their quantum fluctuations cannot in general be independently minimized. Each optimized layer can readjust their balance, while additional layers allow the reference dressing to reorganize correlations over increasingly accessible spatial scales~\cite{PengXieZhang2026}. This gives a physical reason to test whether the competing descriptions display critical scaling even without an explicit spectral filter. The two independently optimized phase-conditioned states are
\begin{equation}
\ket{\psi_{b,p}(\boldsymbol\theta_b;g)}
=U_{b,p}\cdots U_{b,1}\ket b,\qquad b=F,P,
\label{eq:hva_states}
\end{equation}
with $\ket F=\ket0^{\otimes L}$ and $\ket P=\ket+^{\otimes L}$ as in Sec.~II. The layer operators are
\begin{equation}
\begin{aligned}
U_{F,\ell}&=e^{-i(a_{F,\ell}K_1+b_{F,\ell}K_2)}e^{-ic_{F,\ell}K_x},\\
U_{P,\ell}&=e^{-ic_{P,\ell}K_x}e^{-i(a_{P,\ell}K_1+b_{P,\ell}K_2)}.
\end{aligned}
\label{eq:hva}
\end{equation}
The rightmost factor acts first: the field dresses the ordered reference, whereas the interactions dress the polarized reference. Each layer has three adjustable angles per branch; both states independently minimize the energy of the same target Hamiltonian. Depth continuation uses interpolated previous-depth parameters and additional starts~\cite{Zhou2020,mt_Grant2019}. The energy density and its parameter derivatives are evaluated by a differentiable infinite-MPS contraction, followed by quasi-Newton optimization. We compare independent starts and larger contraction ranks, and retain resolved gain differences before extracting the finite-height roots (Appendix~\ref{app:numerics}).

With gains between $p_\pm=p\pm1$, increasing depth reduces $A_p$ and narrows $W_p$ in both models [Fig.~\ref{fig:constructions}]. The emerging consistency of the two branches is therefore observable not only through lower energies, but also through the convergence of their critical fluctuations and the sharpening of their comparative response. The same generator-based variational principle extends to open-system steady-state preparation through the Lindblad variational ansatz (LVA)~\cite{FanZhang2026LVA}.

\subsection{Universal discriminative scaling across constructions}
The central result is that three physically different ways of approaching the critical state yield the same class-sensitive exponent relation between two separately measured quantities. Figure~\ref{fig:intrinsic} compares their raw $A$--$W$ curves; Table~\ref{tab:slopes} gives the effective slopes extracted from the same qualified data. The amplitudes retain substantial protocol dependence, whereas the Ising trends are nearly linear and the Potts trends follow a smaller power close to $2/3$. The critical fixed point thus constrains a relation between incomplete descriptions even as the manner of constructing them changes.

\begin{table}[t]
\caption{Effective logarithmic slopes $\zeta_{\mathrm{eff}}$ of $A$ versus $W$ in Fig.~\ref{fig:intrinsic}. Each fit uses five qualified resource values, except Potts HVA (four). The asymptotic predictions are $1$ for Ising and $2/3$ for Potts; finite-resource corrections remain visible.}
\label{tab:slopes}
\begin{ruledtabular}
\begin{tabular}{lcc}
Construction & Ising & Three-state Potts \\
\hline
ITE & 1.000 & 0.671 \\
ASP & 0.956 & 0.683 \\
HVA & 0.964 & 0.628 \\
\end{tabular}
\end{ruledtabular}
\end{table}

ITE provides the clearest realization, because spectral filtering and the gain--variance identity account for both scales. ASP and HVA support the same class-dependent relation through different excitation and fluctuation mechanisms. Their distinct $A$--$W$ prefactors show that the relation, rather than an individual trajectory, carries the universal information. Finite-depth corrections remain visible for Potts HVA, and the shorter higher-order ASP sweeps have not reached the same scaling regime.

\section{Discussion and conclusions}
The results suggest a relational characterization of criticality: distinct phase-conditioned descriptions address the same physical target, and the scaling of their residual disagreement relative to their comparative response reflects the operator--field structure of the critical fixed point. This offers a physical basis for understanding why phase comparisons can be informative near transitions. Although our scaling analysis uses an independently determined $g_c$, crossings of uncentered gain-contrast curves at different resources suggest a possible route to locating it. Related comparative strategies appear in delta-VQE~\cite{Shi2023} and learning by confusion~\cite{vanNieuwenburg2017}, which use different observables.

The exponent is class-dependent, whereas the $A$--$W$ prefactors depend on the preparation protocol. This separation between universal relational scaling and protocol-specific construction also raises the question of whether richer comparative observables can support a predictive renormalization flow.

In summary, we have formulated discriminative scaling as a relation between the residual disagreement of two phase-based descriptions and the crossover width of their relative improvement. We have derived its class-dependent exponent and tested it across three constructions in interacting Ising and Potts chains. Quantum criticality can thus be probed not only through properties of a critical state, but also through universal relations between its incomplete descriptions.

\begin{acknowledgments}
This work was supported by the National Natural Science Foundation of China (Grants No. 12375013 and No. 12547109) and by the Guangdong Provincial Quantum Science Strategic Initiative (Grant No. GDZX2503008).
\end{acknowledgments}

\appendix
\section{Exact Ising benchmark}
\label{app:exact}
For $J_2=0$, the Jordan--Wigner transformation reduces Eq.~(\ref{eq:ising}) to momentum-pair blocks $h_k=-\boldsymbol d_k\cdot\boldsymbol\sigma$, where $\boldsymbol d_k=(\sin k,0,g-\cos k)$, $r_k=|\boldsymbol d_k|$, and $0<k<\pi$~\cite{ph_Lieb1961,Pfeuty1970}. The pair excitation energy is $2r_k$. The reference Bloch vectors for symmetry-even observables are $\boldsymbol n_F=(\sin k,0,-\cos k)$ and $\boldsymbol n_P=(0,0,1)$. With $\hat{\boldsymbol d}_k=\boldsymbol d_k/r_k$, let $c_b=\boldsymbol n_b\cdot\hat{\boldsymbol d}_k$ and $D_b=1+c_b+(1-c_b)e^{-4\tau r_k}$. Imaginary-time filtering gives the excited-pair occupation and Bloch vector
\begin{align}
 p_b&=\frac{(1-c_b)e^{-4\tau r_k}}{D_b},\\
 \boldsymbol s_b&=(1-2p_b)\hat{\boldsymbol d}_k
 +\frac{2e^{-2\tau r_k}}{D_b}(\boldsymbol n_b-c_b\hat{\boldsymbol d}_k).
\end{align}
The energy and variance densities are obtained from
\begin{align}
 e_b-e_0&=\frac{1}{\pi}\int_0^\pi r_kp_b\,dk,\\
 v_b&=\frac{2}{\pi}\int_0^\pi r_k^2p_b(1-p_b)\,dk.
\end{align}
At $g_c=1$, $c_F=c_P=\sin(k/2)$: the energies coincide but the local observables differ. The momentum averages of $s_{b,z}$ and $\sin k\,s_{b,x}-\cos k\,s_{b,z}$ give $\langle X\rangle_b$ and $\langle ZZ\rangle_b$, respectively. In the two-generator convention $\boldsymbol u=(-\langle ZZ\rangle/2,-\langle X\rangle/2)$, the normalized thermal direction is $(-1,1)/\sqrt2$. The local disagreement is
\begin{equation}
 A_\tau=\frac{\sqrt2}{\pi}\int_0^\pi
 \frac{\cos^2(k/2)\,dk}{\cosh(4\tau s)+s\sinh(4\tau s)},
 \quad s=\sin(k/2).
\end{equation}
Setting $y=2\tau k$ at large $\tau$ gives $A_\tau\sim(\pi\sqrt2\,\tau)^{-1}\int_0^\infty\operatorname{sech}y\,dy=(2\sqrt2\,\tau)^{-1}$.

To compute the width, set $x=\tau(g-1)$, $y=\tau k$, and $\rho=\sqrt{x^2+y^2}$. The scaling occupations are
\begin{equation}
 p_\pm=\frac{(1\mp x/\rho)e^{-4\rho}}
 {1\pm x/\rho+(1\mp x/\rho)e^{-4\rho}},
\end{equation}
for $F$ ($-$) and $P$ ($+$). At fixed $h$, gains are asymptotically proportional to the variances. Defining $I_\pm(x)=\int_0^\infty\rho^2p_\pm(1-p_\pm)\,dy$ gives the odd scaling contrast
\begin{equation}
 \mathcal B(x)=\frac{I_-(x)-I_+(x)}{I_-(x)+I_+(x)}.
\end{equation}
Since $B_\tau(1)=0$, the roots approach $\pm x_\eta$, where $\mathcal B(x_\eta)=\eta$. Quadrature gives $x_{0.35}\simeq0.15$ and $W_\tau\sim x_\eta/\tau$, with $A_\tau/W_\tau\simeq2.35$ (using the unrounded root).

\section{Numerical methods}
\label{app:numerics}
\emph{Equilibrium calibration.---} The comparison centers for all three protocols are $g_c\simeq1.325368$ (Ising) and $1.1520625$ (Potts). The normal to the critical surface $\kappa_x=\kappa_1g_c(\kappa_2/\kappa_1)$ in the three-generator space is proportional to $(-g_c+J_2g_c',-g_c',1)$. It is fixed from finite-size crossings of scaled magnetic gaps~\cite{Nightingale1976}, with derivatives obtained from the gap derivatives, and independently checked against spectral matrix elements~\cite{Zou2020}. The frozen unit vectors are $(-0.478019,-0.740413,0.472532)$ and $(-0.488207,-0.724249,0.486946)$, respectively. Numerical sensitivities are conditional on the fixed centers.

\emph{Infinite-chain evolution.---} For local dimension $q=2,3$, define $P_{jk}=\sum_a\ket{a,a}\bra{a,a}_{jk}$ and $Q_j=\ket+\bra+_j$. The implementation uses $\widetilde H=-\sum_j(P_{j,j+1}+J_2P_{j,j+2}+gQ_j)$, which differs from the main-text Hamiltonian only by $-L(1+J_2+g)/q$. This shift cancels in branch differences and gains. Two-site blocks form a two-block MPS cell. The interblock coupling for $(a,b)$ and $(c,d)$ is $P_{bc}+J_2(P_{ac}+P_{bd})$. Spatial gates commute before truncation. The field and interaction groups are applied by symmetric splitting,
\begin{equation}
 e^{-s\widetilde H}\simeq e^{-s\widetilde H_x/2}
 e^{-s\widetilde H_z}e^{-s\widetilde H_x/2},
\end{equation}
where $s=\delta\tau$ for ITE and $s=i\delta t$ for ASP, with midpoint couplings in the latter. Two-block updates use singular-value truncation with relative cutoff $10^{-11}$ and rank cap $\chi$. Local densities are evaluated with both dominant transfer environments, averaging the two block origins~\cite{mt_Vidal2007,mt_Orus2008}.

ITE uses $\tau=8,12,16,24,32$, $(\delta\tau,\chi)=(1/16,36)$ and gains between $\tau\pm1/4$. Widths are checked at $\chi=48$ and, for $\tau=8,16,32$, at $\delta\tau=1/32$. ASP uses $T=16,24,32,48,64$ (Ising) and $12,16,24,32,48$ (Potts), with separate ramps at $T_\pm=(1\pm1/4)T$. The fine configuration $(\delta t,\chi)=(0.025,36)$ is compared with $(0.05,24)$ at the same fields. Maximum relative amplitude sensitivities are $0.11\%$ (ITE) and $0.48\%$ (ASP), and width envelopes are $1.8\%$ and $4.81\%$, respectively (rounded).

\emph{HVA and depth continuation.---} The commuting gates in Eq.~(\ref{eq:hva}) are applied exactly before MPS truncation. At shallow depth, the local causal cone is contracted exactly (Ising $p\leq3$, Potts $p\leq2$); deeper circuits use differentiable infinite-MPS contractions and BFGS with reverse-mode derivatives through the retained-subspace SVD. For each field, branch and seed, let $\boldsymbol\theta_j$ denote the three angles of layer $j=0,\ldots,p-1$. After $2\pi$ unwrapping, initialize depth $p+1$ by~\cite{Zhou2020}
\begin{equation}
 \boldsymbol\theta'_j=\frac{j}{p}\boldsymbol\theta_{j-1}
 +\left(1-\frac{j}{p}\right)\boldsymbol\theta_j,
 \quad j=0,\ldots,p,
\end{equation}
with endpoint extension $\boldsymbol\theta_{-1}=\boldsymbol\theta_0$ and $\boldsymbol\theta_p=\boldsymbol\theta_{p-1}$. Depth one uses four starts. At larger depths, zero-layer embeddings of the best-energy envelope and their perturbations check optimization without changing the interpolation ancestry of $A$ and $W$. Deeper runs increase rank in stages (singular-value cutoff $2\times10^{-8}$, final center rank cap $128$, gradient tolerance $10^{-6}$). Two seeds check each trajectory. The displayed depths are $p=3,\ldots,7$ for Ising and $p=3,\ldots,6$ for Potts; the gains use $p\pm1$.

\emph{Width extraction.---} The roots of Eq.~(\ref{eq:W}) use $\eta=0.35$ throughout. ITE employs shape-preserving cubic interpolation of the field scan; ASP and HVA use piecewise-linear interpolation of qualified, bracketed roots. The brackets are checked against numerical gain sensitivities, including that of the common center. For HVA, endpoint energy sensitivities include inter-seed discrepancies, differences from the energy envelope and rank changes, with floor $2\times10^{-10}$. If $S=G_F+G_P$ and $\delta S$ is the sum of the four endpoint energy sensitivities, the contrast sensitivity is bounded by $(1+|B|)\delta S/(S-\delta S)$ for $S>\delta S$. We require $S\ge50\delta S$, connected qualified fields, and nonnegative gains within their sensitivities; centers and root-defining points satisfy a contrast tolerance $0.015$ and maximum ancestral gradient $10^{-6}$. Root brackets $[l_-,u_-]$ and $[l_+,u_+]$ imply $W\in[(l_+-u_-)/2,(u_+-l_-)/2]$. These empirical checks are not global optimization bounds. Table~\ref{tab:slopes} uses unweighted log--log fits of the qualified points.

\bibliography{references}
\end{document}